\documentclass[a4paper,11pt]{article}

\usepackage{pos}
\usepackage{slashed}
\usepackage[font=small, labelfont=bf, textfont={small,it}]{caption}

\newcommand{\vs}[1]{\vspace{#1\baselineskip}}
\newcommand{\hs}[1]{\hspace{#1\baselineskip}}
\newcommand{\sst}[1]{\scriptscriptstyle{#1}}
\newcommand{\Tr}{\mathrm{Tr}}
\newcommand{\sstrm}[1]{\scriptscriptstyle{\mathrm{#1}}}
\newcommand{\dd}{\mathrm{d}}
\newcommand{\ee}{\mathrm{e}}
\newcommand{\ii}{\mathrm{i}}
\newcommand{\A}{{\mathcal{A}}}
\newcommand{\subA}{{\sst{\mathcal{A}}}}
\renewcommand{\S}{{\scriptscriptstyle{\mathrm{S}}}}
\newcommand{\E}{{\scriptscriptstyle{\mathrm{E}}}}
\renewcommand{\top}{{\scriptscriptstyle{\mathrm{top}}}}
\newcommand{\Nf}{N_{\scriptscriptstyle{\mathrm{f}}}}
\newcommand{\mf}{m_{\scriptscriptstyle{\mathrm{f}}}}

\title{Non-perturbative QCD inputs for axion phenomenology: status and perspectives}
\ShortTitle{Non-perturbative QCD inputs for axion phenomenology: status and perspectives}

\author*[a]{Claudio Bonanno}

\affiliation[a]{Albert Einstein Center for Fundamental Physics, Institute for Theoretical Physics, University of Bern, Sidlerstra{\ss}e 5, CH-3012 Bern, Switzerland}

\emailAdd{claudio.bonanno@unibe.ch}

\abstract{I will review the status of non-perturbative QCD inputs for axion phenomenology. I will summarize existing lattice QCD results, and I will outline how they compare with available predictions coming from chiral effective theories and semiclassics. I will conclude delineating the main future directions that are currently being explored to further develop this field.}

\FullConference{
4th General Meeting of COST Action COSMIC WISPers (CA21106)\\
4th Training School of the COST Action COSMIC WISPers (CA21106) (COSMIC-WISPers2026)\\
22-25 June and 16-20 June, 2026\\
Corfu, Greece\\}

\begin{document}
\maketitle

\section{Introduction}

In Quantum Chromo-Dynamics (QCD), the gauge-field space can be subdivided into disconnected sectors labelled by the value of the integer topological charge $Q$,
\begin{equation}
Q=\int \dd^4x\,q(x), \qquad q(x)=\frac{1}{64\pi^2}\varepsilon^{\mu\nu\rho\sigma}G^a_{\mu\nu}(x)G^a_{\rho\sigma}(x).
\end{equation}
The topological charge can be coupled to the standard QCD action via a new coupling, the $\theta$ parameter. While at $\theta=0$ the theory is CP-symmetric, since $Q$ is CP-odd a non-zero $\theta$ introduces strong CP violations. This has important physical consequences, e.g., CP-odd quantities such as the neutron electric dipole moment (nEDM) acquire a non-vanishing value at non-zero $\theta$. The experimental upper bound on the nEDM~\cite{Abel:2020pzs} implies $\vert\theta\vert_{\sstrm{exp}}\lesssim 10^{-10}$. The absence of a mechanism to explain why $\theta=0$ in the Standard Model poses a conundrum known as the strong CP problem.

A possible solution is the Peccei--Quinn (PQ) axion~\cite{Peccei:1977hh,Weinberg:1977ma,Wilczek:1977pj}, a hypothetical particle emerging as the pseudo-Goldstone of a new axial $\mathrm{U}(1)_{\sstrm{PQ}}$ symmetry. Its anomalous coupling to $q(x)$ and the shift symmetry it enjoys set $\theta \to 0$ via a field redefinition, solving the strong CP problem. 

Several important axion physical properties can be determined from pure-QCD inputs. In this proceeding I will review the status of non-perturbative QCD inputs for axion phenomenology, and I will discuss future prospects to further develop this research field.

\vs{-0.5}
\section{QCD free energy and axion potential}

The $\theta$-dependence of the QCD free energy density $f$ plays a key role in axion phenomenology:
\begin{equation}
f(T,\theta)=-\frac{1}{V}\log\left[\frac{Z(T,\theta)}{Z(T,0)}\right],\qquad Z(T,\theta)=\int [\dd A] \prod_{\mathrm{f}\,=\,1}^{\Nf}\det(\slashed{D}+\mf)\, \exp\left\{-S^{\sstrm{(E)}}_{\sstrm{YM}}+\ii \theta Q\right\},
\label{eq:free}
\end{equation}
with $T$ the temperature and $V=V_s/T$ ($V_s =$ spatial volume). The partition function $Z(T,\theta)$ is given by a thermal Euclidean path integral, with periodic gauge fields $A_\mu(x)$ and antiperiodic conditions for quark fields along the time direction, whose extent is $1/T$. The free energy density is an even function of $\theta$ (being $Q$ CP-odd), it is $2\pi$-periodic, and has a global minimum at $\theta=0$. Its Taylor expansion around $\theta=0$ is customarily parameterized as follows:
\begin{equation}
f(T,\theta) =\frac{1}{2}\chi(T)\theta^2 \left[1+b_2(T)\theta^2+\mathcal{O}(\theta^4)\right],
\label{eq:exp}
\end{equation}
\begin{equation}
\text{where} \qquad\quad \chi =\frac{\langle Q^2\rangle}{V}\bigg\vert_{\theta\,=\,0},\qquad
b_2=-\frac{1}{12}\frac{\langle Q^4\rangle-3\langle Q^2\rangle^2}{\langle Q^2\rangle}\bigg\vert_{\theta\,=\,0}.
\label{eq:cumulants}
\end{equation}
The coefficients of the Taylor expansion of $f(T,\theta)$ around $\theta=0$ are related to the cumulants of $\mathcal{P}(Q)$, the path-integral topological charge probability distribution at $\theta=0$. The leading $\mathcal{O}(\theta^2)$ coefficient is the topological susceptibility $\chi$, proportional to the variance of $\mathcal{P}(Q)$. Higher-order coefficients $b_{2n}$ are instead proportional to higher-order cumulants of $\mathcal{P}(Q)$.

Integrating out QCD after shifting the axion field $\A$ to absorb $\theta$, the axion effective potential is $\mathcal{V}_{\sstrm{eff}}(T,\A)=f(T,\theta=\frac{\A}{f_\subA})$, with $f_\subA$ the axion decay constant. Writing $\mathcal{V}_{\sstrm{eff}}(T,\A)=\frac{1}{2}m_\subA^2 \A^2+\frac{1}{4!}\lambda_\subA \A^4+\mathcal{O}(\A^6)$ and matching with the Taylor expansion of $f(T,\theta)$ yields:
\begin{equation}
m_\subA^2(T) = \frac{\chi(T)}{f_\subA^2}, \qquad \qquad
\lambda_\subA(T)=12 \, \frac{\chi(T) b_2(T)}{f_\subA^4}.
\label{eq:axionmass}
\end{equation}
In practice, the dimensionless axion field behaves like a dynamical effective $\theta$ parameter: $\theta_{\sstrm{eff}}=\frac{\A}{f_\subA}$.

The axion effective potential is a crucial ingredient to compute the axion relic abundance from the so-called misalignment mechanism~\cite{Preskill:1982cy,Abbott:1982af,Dine:1982ah}. The equation describing the cosmological evolution of the axion field in the FLRW metric is:
\begin{equation}
\ddot{\A}+3H\dot{\A}+\mathcal{V}^\prime_{\rm eff}(T(t),\A)=0, \qquad \A_0 /f_\subA = \theta_{\sstrm{eff}}^{\sstrm{(0)}} = \theta_0 \ne 0,
\label{eq:misalignment}
\end{equation}
where $H$ is the Hubble rate. One assumes that the axion field starts its evolution away from the minimum of the effective potential (located at $\theta_{\sstrm{eff}} = 0$). At early times, Hubble friction keeps the field close to its initial value, and CP symmetry is broken. As the Universe cools down, the potential drives $\theta_{\sstrm{eff}}$ toward the minimum $\theta_{\sstrm{eff}}=0$, which conserves CP. Eventually, the field will start oscillating around the minimum once its mass is comparable to the Hubble rate. The amplitude of such oscillations can be related to the relic axion number, which can contribute to the cold dark matter abundance. Comparing the axion relic abundance with the observed dark matter density allows (modulo some cosmological assumptions) to put theoretical upper bounds on the axion decay constant $f_\subA$. To this end, QCD inputs about the temperature-dependence of the topological susceptibility and of higher-order coefficients are extremely relevant to determine the time evolution of the shape of $\mathcal{V}_{\sstrm{eff}}$.

\section{Analytical predictions}

In the general case, one needs to resort to first-principles lattice QCD calculations to investigate $\theta$ dependence. However, in certain regimes, one can obtain analytic predictions via suitable approximation schemes. For temperatures sufficiently below $T_c$, with $T_c\simeq 155$ MeV the chiral crossover temperature, one can determine $f(T,\theta)$ from Chiral Perturbation Theory ($\chi$PT). For asymptotically high temperatures $T\gg \Lambda_{\sstrm{QCD}} \sim \mathcal{O}(T_c)$, one can determine $f(T,\theta)$ using the semiclassical Dilute Instanton Gas Approximation (DIGA).

\paragraph{$\chi$PT.}
At low temperatures, one can build an effective chiral Lagrangian where the lightest pseudoscalar mesons are the degrees of freedom. The chiral anomaly allows to trade the $\theta$-parameter for a phase in the quark mass matrix: $\mathcal{M}_{\sstrm{q}}(\theta)=\ee^{\ii \theta/\Nf}\,\mathrm{diag}(\mf)$.
At leading-order in the chiral expansion, the two-flavor ground-state energy $E_{\sstrm{G}}$ (equal to the $T=0$ free energy) reads~\cite{Leutwyler:1992yt,GrillidiCortona:2015jxo}:
\begin{equation}
\frac{E_{\sstrm{G}}(\theta)}{F_\pi^2m_\pi^2} = 1-\sqrt{1-\frac{4z}{(1+z)^2}\sin^2\left(\frac{\theta}{2}\right)},  \qquad z=\frac{m_{\sst{u}}}{m_{\sst{d}}}, \qquad\quad E_{\sstrm{G}}(\theta)\equiv f(0,\theta),
\label{eq:chpt}
\end{equation}
\begin{equation}
\chi =\frac{z}{(1+z)^2}F_\pi^2m_\pi^2,\qquad
b_2 = -\frac{1}{12}\frac{1+z^3}{(1+z)^3}, \qquad \qquad m_\pi^2 = \frac{\Sigma}{F_\pi^2}(1+z)m_{\sst{d}}.
\end{equation}
Here $m_\pi$ and $F_\pi$ are the pion mass and decay constant, and $\Sigma$ is the chiral condensate. In the SU(2) chiral limit $m_{\sst{u}}=m_{\sst{d}}=m\to 0$, the susceptibility vanishes linearly in the quark mass, $\chi\sim m$.

At next-to-leading order (NLO), analytic results depend on additional low-energy constants. We here only quote the two-flavor NLO numerical values for $\chi$ and $b_2$ neglecting isospin breaking, i.e., $m_{\sst{u}}=m_{\sst{d}}=\frac{1}{2}\left(m^{\sstrm{(phys)}}_{\sst{u}}+m^{\sstrm{(phys)}}_{\sst{d}}\right)$: $\chi=[77.9(4)\text{ MeV}]^4$ and $b_2=-0.022(1)$~\cite{GrillidiCortona:2015jxo,Lu:2026fhg}. Temperature effects in $\chi$PT give a mild suppression of $\chi$ and $b_2$ as $T$ is increased towards $T_c$~\cite{GrillidiCortona:2015jxo,Lu:2026fhg}. Close to or above $T_c$, however, $\chi$PT is expected to be unreliable due to approximate chiral symmetry restoration.

\paragraph{DIGA.}
At asymptotically high temperatures the gauge coupling becomes small, and one can model the thermal state of QCD as a dilute gas of weakly-interacting topological objects possessing elementary topological charge $Q=\pm 1$ (instantons/anti-instantons). Treating instantons/anti-instantons as independent identical pseudo-particles, one obtains~\cite{tHooft:1976snw,Gross:1980br,Boccaletti:2020mxu}:
\begin{equation}
f(T,\theta)=\frac{2Z_1(T)}{V}(1-\cos\theta) =\chi(T)(1-\cos\theta),\qquad\, \chi(T) = \frac{2Z_1(T)}{V}, \qquad b_2(T)=-\frac{1}{12},
\label{eq:diga}
\end{equation}
with $Z_1(T)$ the one-instanton partition function. The diluteness assumption thus fixes completely the $\theta$-dependence of $f$ up to a temperature-dependent pre-factor, determining the susceptibility. To predict $\chi(T)$, one needs additional assumptions. At weak coupling, one can evaluate $Z_1(T)$ via a saddle-point approximation. At one-loop, one obtains:
\begin{equation}
\chi(T) \sim  T^4\left(\frac{\Lambda_{\sstrm{QCD}}}{T}\right)^{\beta_0} \prod_{\mathrm{f}\,=\,1}^{\Nf}\frac{\mf}{T}, \qquad  \beta_0=\frac{11}{3}N_{\sstrm{c}}-\frac{2}{3}\Nf.
\label{eq:digapower}
\end{equation}
For $N_{\sstrm{c}}=3$ and $\Nf=3$, Eq.~\eqref{eq:digapower} predicts a strong power-law suppression $\chi(T) \sim T^{-8}$. In the SU(2) chiral limit, DIGA also predicts a stronger chiral suppression with respect to $\chi$PT, i.e., $\chi \sim m^2$.

\section{Lattice results}

\subsection{Topological susceptibility \texorpdfstring{$\chi$}{chi} and quartic coefficient \texorpdfstring{$b_2$}{b2}}

Determining the topological susceptibility at high $T$ with light quarks on the lattice presents several serious challenges. When adopting non-chiral fermion discretizations, the fermion determinant fails to efficiently suppress gauge configurations with non-zero topological charge, due to the absence of exact zero-modes in the spectrum. This results in large cut-off effects for $\chi$.

Lattice artifacts could in principle be tamed performing calculations closer to the continuum limit. This is in practice prevented by a serious sampling problem of the topological charge showing up at fine lattice spacings, known as topological freezing~\cite{Alles:1996vn,DelDebbio:2004xh,Vicari:2008jw,Schaefer:2010hu}. Monte Carlo algorithms employed to sample the path-integral probability distribution tend to remain trapped in a fixed topological sector, thus making a reliable calculation of the cumulants of the topological charge distribution extremely difficult. This problem worsens at high temperatures, where lattice artifacts are controlled by $a T=1/N_{\tau}$ ($a=$ lattice spacing, $N_{\tau}=$ number of temporal lattice points). Keeping $aT$ small requires $N_{\tau}\gtrsim \mathcal{O}(10)$, i.e., very fine lattice spacings when $T$ is large.

Finally, at high $T$, there is another sampling problem of $Q$ arising from the strong suppression of $\chi(T)$  above $T_c$. For typically employed lattice volumes, this causes a rapid suppression of $\langle Q^2\rangle = \chi V$ as $T$ is increased, making the probability of observing a topological fluctuation extremely low.

\begin{figure}[!t]
\centering
\includegraphics[width=0.4\linewidth]{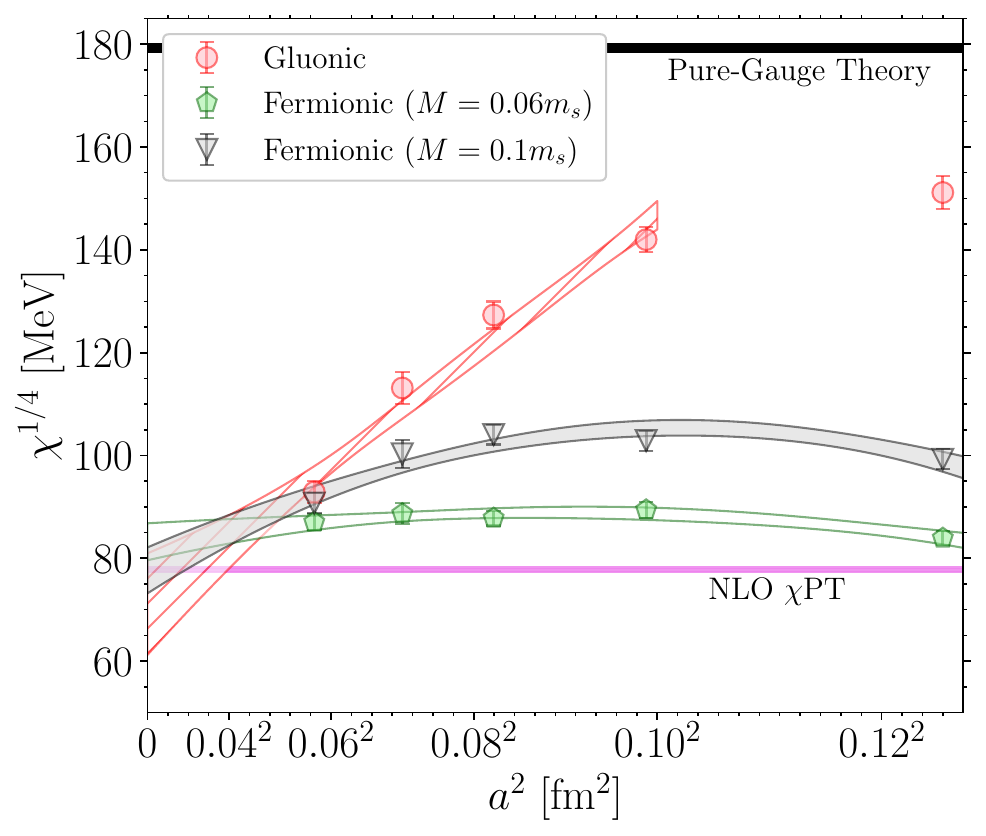}
\includegraphics[width=0.58\linewidth]{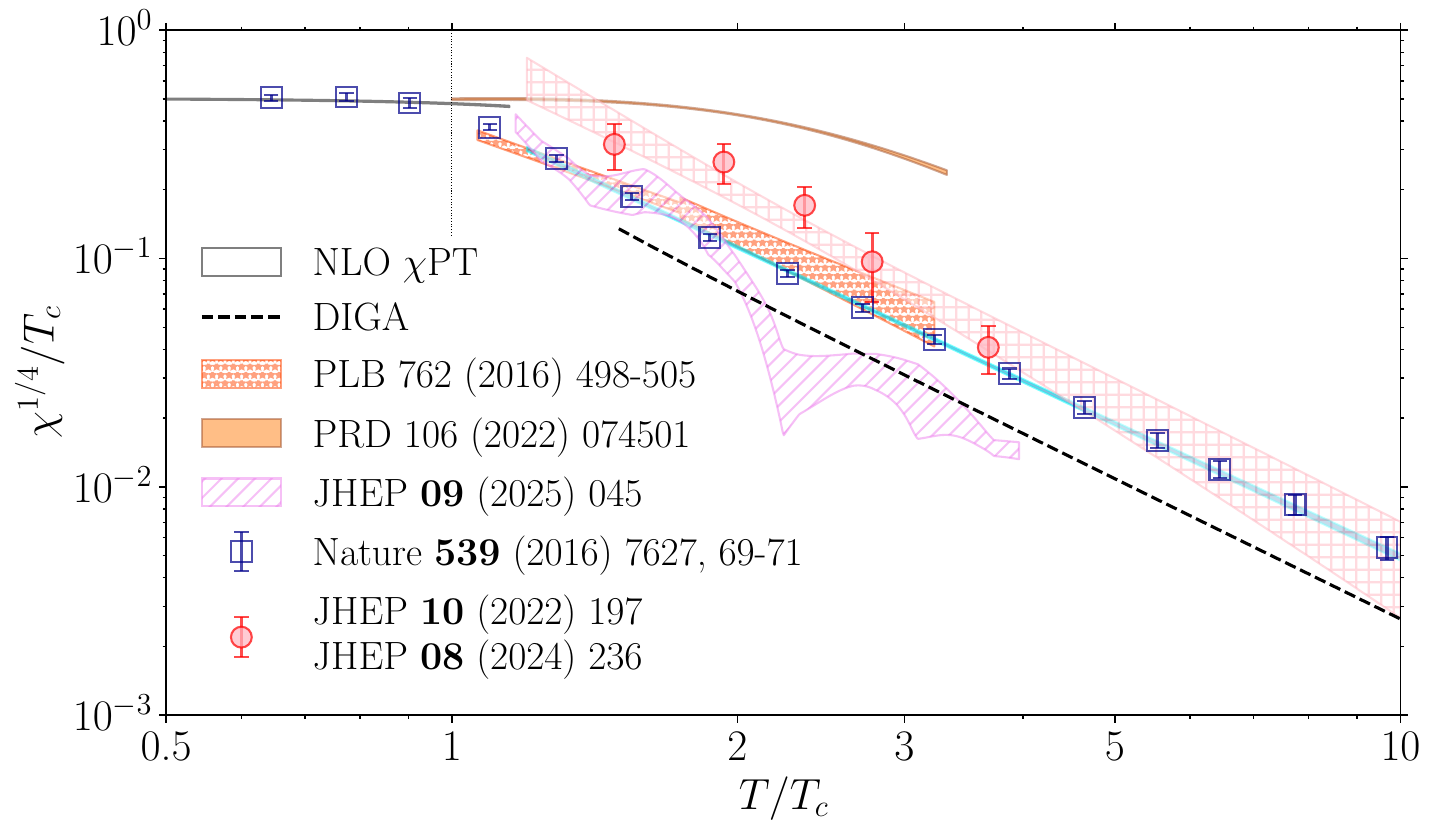}
\caption{Left panel: continuum limit of $\chi^{1/4}$ at $T=0$ of Ref.~\cite{Athenodorou:2022aay} from gluonic and spectral-projectors fermionic definitions (figure taken from~\cite{Bonanno:2026zzf}). Right panel: Topological susceptibility $\chi^{1/4}/T_c$ as a function of $T/T_c$ from the lattice studies~\cite{Petreczky:2016vrs,Chen:2022fid,Kotov:2025ilm,Borsanyi:2016ksw,Athenodorou:2022aay,Bonanno:2024zyn} (with $T_c=155$ $\mathrm{MeV}$ the chiral crossover temperature). The right panel also shows the $\chi$PT~\cite{GrillidiCortona:2015jxo} and the DIGA~\cite{Borsanyi:2016ksw,Boccaletti:2020mxu} predictions.}
\label{fig:chi}
\end{figure}

At zero temperature, these difficulties can be controlled reasonably well, and the continuum extrapolation of $\chi$ at $T=0$ is under control and in good agreement with NLO $\chi$PT~\cite{Bonati:2015vqz,Borsanyi:2016ksw,Athenodorou:2022aay}, cf.~the example in the left panel of Fig.~\ref{fig:chi}. At finite $T$ the situation is less clear, and currently there is no general consensus on $\chi(T)$. A summary plot of different determinations of $\chi(T)$ at high $T$ is shown in Fig.~\ref{fig:chi} (right panel). Qualitatively, most calculations find a power-law suppression of $\chi(T)$ with an exponent that is compatible with the DIGA prediction. However, no overall quantitative agreement on the actual values of $\chi(T)$ has been reached yet.

The calculation of Ref.~\cite{Borsanyi:2016ksw} uses an ad hoc prescription to identify the would-be zero Dirac eigenmodes and reweight configurations according to their expected continuum lowest $\slashed{D}$ eigenvalues. To avoid the sampling problems of the topological charge, they determine the susceptibility from an integral method based on fixed-topology simulations restricted to $Q=0, \pm 1$.

Other authors try to reduce cut-off effects by adopting fermionic discretizations of the topological susceptibility. Refs.~\cite{Petreczky:2016vrs,Kotov:2025ilm}, for example, use a proxy for $\chi$ based on the disconnected chiral susceptibility. These two quantities can be related assuming chiral-symmetry restoration and neglecting explicit $\mathcal{O}(m)$ chiral symmetry breaking from the quark mass term. Despite using the same approach, results of~\cite{Petreczky:2016vrs,Kotov:2025ilm} appear to be discrepant for $T\gtrsim 2T_c \approx 300$ MeV.

The authors of~\cite{Athenodorou:2022aay}, instead, adopt a fermionic spectral-projectors definition of $\chi$, based on a sum over low-lying Dirac eigenmodes, finding reduced cut-off effects with respect to the customary gluonic definition. At high temperatures error bars are however still large. For the highest temperature $T=570$ MeV, in Ref.~\cite{Bonanno:2024zyn} it was shown that adopting a novel algorithmic strategy (based on Parallel Tempering on Boundary Conditions~\cite{Hasenbusch:2017unr,Bonanno:2020hht} and multicanonical simulations~\cite{Jahn:2018dke,Bonati:2018blm}) allows to bypass both sampling problems of the topological charge earlier discussed, enabling a reliable determination of the continuum limit of $\chi$. Results of~\cite{Athenodorou:2022aay} show some tensions with those of~\cite{Borsanyi:2016ksw} below $T\approx 400$ MeV.

Finally, Ref.~\cite{Chen:2022fid} provided the first gluonic determination of $\chi$ from chiral domain-wall fermion simulations. The preliminary results of another domain-wall investigation were recently reported in Ref.~\cite{Kanamori:2026sep}, where discrepancies with respect to~\cite{Chen:2022fid} were found.

The quartic coefficient $b_2$ is more difficult to determine than $\chi$, especially at low temperatures, due to a rapid degradation of the signal-to-noise ratio on larger volumes. At high $T$, where the topological charge distribution is narrower, it is instead easier to determine it. Current results indicate that $b_2$ is compatible with the DIGA prediction $b_2=-1/12$ for $T\gtrsim 2T_c \approx 300$ MeV~\cite{Bonati:2015vqz,Kotov:2025ilm}. Ref.~\cite{Kotov:2025ilm} also provided an exploratory study of the full shape of $f(T,\theta)$ via reweighting. The authors report preliminary evidence for a change in $f(T,\theta)$ around $T\approx 300$ MeV to a DIGA-like shape, although large error bars preclude definitive conclusions.

\subsection{Sphaleron rate}

\begin{figure}[!t]
\centering
\includegraphics[width=0.6\linewidth]{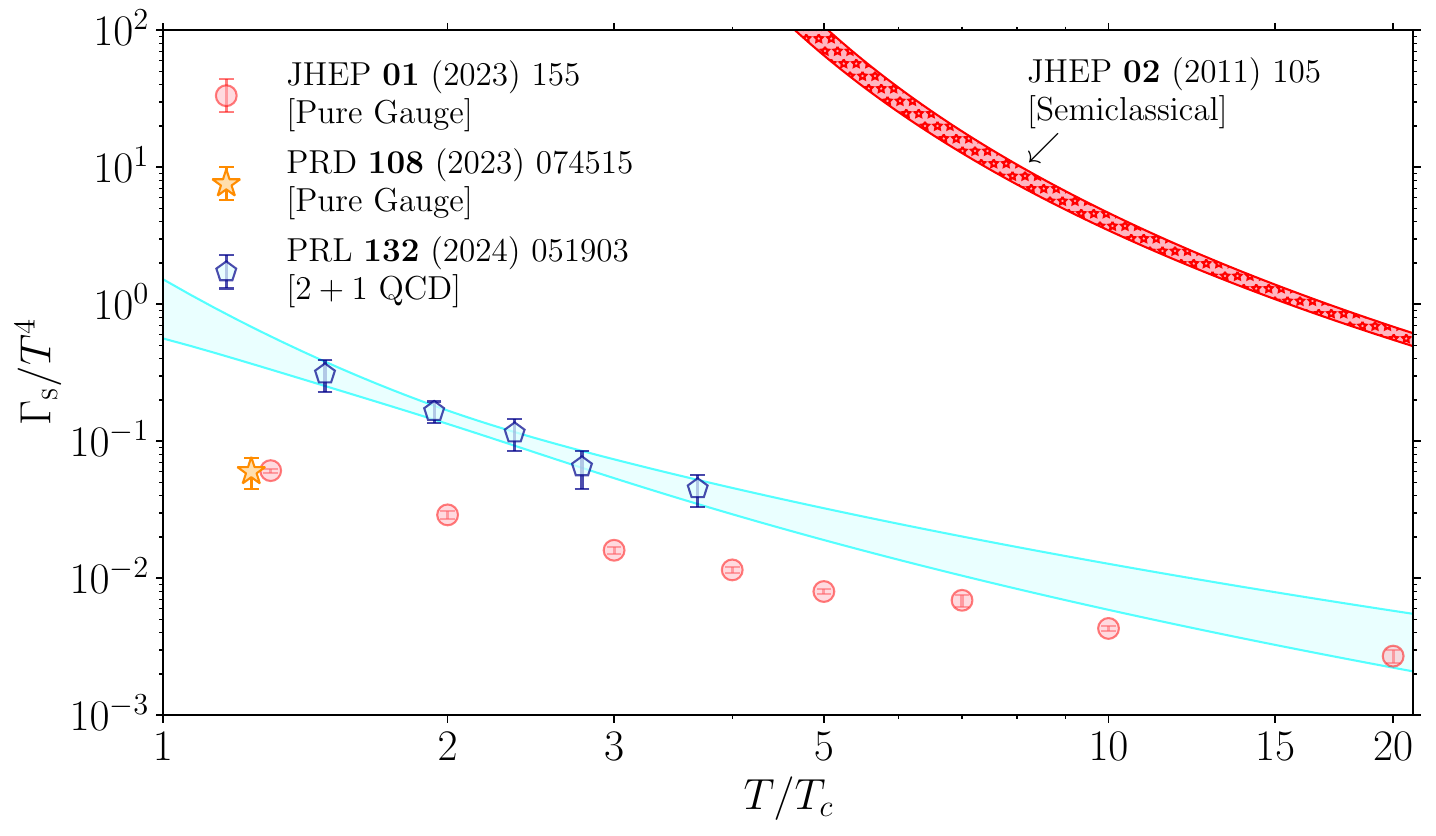}
\caption{Lattice results for the sphaleron rate $\Gamma_\S/T^4$ in $\mathrm{SU}(3)$
pure-gauge theory~\cite{BarrosoMancha:2022mbj,Bonanno:2023ljc} and in $\Nf=2+1$ QCD at the physical point~\cite{Bonanno:2023thi}. The temperature is normalized with the critical deconfinement temperature in the pure-gauge case, and with the chiral crossover temperature in the full QCD case. The shaded band shows the fit to the QCD data with a semiclassical ansatz. The semiclassical result of~\cite{Moore:2010jd} is also shown.}
\label{fig:sph}
\end{figure}

Axions can also be produced thermally in the early Universe~\cite{Notari:2022ffe,Bianchini:2023ubu,Bouzoud:2026rur,Guin:2026kbp}. In this respect, a key quantity is the QCD topological rate $\Gamma_\top$:
\begin{equation}
\hs{-0.35}
\Gamma_\top(\omega,\vec p)=
\int \dd t\,\dd^3x\,
\ee^{\ii (\omega t-\vec p\cdot\vec x)}\langle q(\vec x,t)q(\vec 0,0)\rangle_T, \,\,\, \langle\mathcal{O}\rangle_T= \Tr\left[\mathcal{O} \,\ee^{-\frac{1}{T}\mathcal{H}_{\sstrm{QCD}}}\right] / \Tr\left[\ee^{-\frac{1}{T}\mathcal{H}_{\sstrm{QCD}}}\right].
\label{eq:toprate}
\end{equation}
The on-shell topological rate is related to the axion thermal creation/annihilation rates $\Gamma_\subA^{\sst{(-)}}=  \frac{\Gamma_\top(E_{\vec{p}},\vec{p})}{2E_{\vec p}f_\subA^2}$ and $\Gamma_\subA^{\sst{(+)}}=\ee^{-E_{\vec p}/T}\Gamma_\subA^{\sst{(-)}}$, with $E_{\vec p}=\sqrt{m_\subA^2+\vec p^{\,2}}$. The zero-energy, zero-momentum limit of $\Gamma_\top$ defines the sphaleron rate
$\Gamma_\S=\Gamma_\top(0,\vec{0})$, i.e., the real-time diffusion rate of Chern--Simons number density. The lattice determination of $\Gamma_\S$ proceeds through the Kubo relation:
\begin{equation}
\hs{-0.4}\Gamma_\S =2T\lim_{\omega\,\to\,0}\frac{\rho(\omega)}{\omega}, \quad\,\, G_\E(\tau) \equiv \int\dd^3x\,\langle q(\vec x,\tau)q(\vec 0,0)\rangle =-\int_0^\infty\frac{\dd\omega}{\pi}\,\rho(\omega)
\frac{\cosh\left(\frac{\omega}{2T}-\omega\tau\right)}{\sinh\left(\frac{\omega}{2T}\right)}.
\label{eq:kubo}
\end{equation}
Only the Euclidean correlator $G_\E(\tau)$ is accessible on the lattice, whereas the spectral density $\rho(\omega)$ is needed for $\Gamma_\S$. The inversion of the integral relation in Eq.~\eqref{eq:kubo} requires the resolution of an ill-conditioned inverse problem. In~\cite{Bonanno:2023ljc}, the model-independent Hansen--Lupo--Tantalo (HLT) method~\cite{Hansen:2019idp} has been employed to determine the smeared spectral density of the lattice correlator $G_{\E}(\tau)$. Since the correlator is determined at finite lattice spacing, and from smoothened gauge configurations to deal with the lattice renormalizations of the topological charge density, one has to take three limits to determine $\Gamma_\S$: continuum limit, zero-smearing limit and zero-smoothing limit.

In Ref.~\cite{Bonanno:2023ljc} the new HLT-based method was applied to the pure-gauge theory, finding agreement with the previous study~\cite{BarrosoMancha:2022mbj}, adopting an ad hoc method to avoid the inverse problem. Then, the same authors of~\cite{Bonanno:2023ljc} employed the new HLT-based method to provide the first determination of $\Gamma_\S$ in 2+1 QCD with physical quark masses~\cite{Bonanno:2023thi}. The temperature-dependence of the sphaleron rate is shown in Fig.~\ref{fig:sph}. The full-QCD values of $\Gamma_\S/T^4$ turn out to be larger than pure-gauge ones. A fit ansatz based on the weak-coupling functional form, $\Gamma_\S/T^4 \sim \alpha_{s}^5$~\cite{Moore:2010jd}, gives a good description of the full QCD data. The semiclassical prediction of~\cite{Moore:2010jd} is also shown in Fig.~\ref{fig:sph} for comparison.

\section{Conclusions and perspectives}

\vs{-0.5}
At zero temperature, the continuum limit of the topological susceptibility appears to be under control, and in agreement with NLO $\chi$PT. At finite temperature, although qualitatively most studies report a DIGA-like power-law suppression of $\chi$ above $T_c$, a clear overall quantitative consensus has not yet been established. Concerning $b_2$, there are currently no results in QCD in the low-$T$ phase, while available high-$T$ results show agreement with the DIGA prediction for $T\gtrsim 2T_c\approx 300$ MeV. Several strategies are being developed to improve this state of affairs, including novel algorithms to mitigate topological freezing, and improved fermion discretizations to reduce cut-off effects.

Concerning the thermal axion rate, more non-perturbative studies of the sphaleron rate and of the topological rate are needed to cover the relevant parameter space for phenomenological applications. Recently, a first proof-of-concept study of the momentum-dependence of the on-shell topological rate in the pure-gauge theory has appeared~\cite{Bonanno:2026ocw} (see also~\cite{Neubauer:2026avh} for a lattice calculation of weighted light-cone moments of $\Gamma_\top$ in the pure-gauge theory). In the future, it would be desirable to extend the topological rate calculation to full QCD, as well as to push the study of the sphaleron rate towards higher temperatures. This will also require the inclusion of a dynamical charm quark.

Beyond $\theta$-dependence and real-time topological fluctuations, in recent times the first non-perturbative lattice calculations of the model-independent QCD contribution to the axion--photon coupling have appeared~\cite{Brandt:2026wir,Lin:2026hbw}, complementing previous $\chi$PT results~\cite{GrillidiCortona:2015jxo}. Refining existing predictions for this quantity is of utmost importance for better constraining existing bounds in the mass-coupling diagram.

Finally, it is worth recalling that the lattice QCD determination of the nEDM is an active field of research~\cite{Liang:2023jfj,Blum:2026hvd}. Current estimates are in the ballpark of the $\chi$PT result~\cite{Guo:2012vf}, but show some tensions, see the discussion in~\cite{Blum:2026hvd}. Quantitative agreement will require better control over cut-off effects, excited-state contamination and chiral extrapolations. This will be key to sharpen the bound on $\vert\theta\vert$ inferred from the experimental limit on the nEDM.

\vs{-0.5}
\begingroup
\setlength{\bibsep}{1pt}

\providecommand{\href}[2]{#2}\begingroup\raggedright\endgroup

\endgroup
\end{document}